\documentclass[cameraready]{Interspeech}

\title{From No Resource to Low Resource: Benchmarking Machine Translation on Oinam–English CONversational (ONE-CON) Dataset}

\author[orcid=0000-0003-2350-7042]{Sahiinii Lemaina}{Veikho}
\author[orcid=0009-0007-3233-707X]{Ajeet Kumar}{Singh}
\author[orcid=0009-0005-7321-9681]{Rajsabi}{Surya}
\author[orcid=0009-0009-8131-7256]{Gyandeep}{Chetia}

\address{
     Indian Institute of Technology Delhi, India \\  SpeechLab, IIT Delhi, India
}

\email{sahiinii@iitd.ac.in, srz258064@iitd.ac.in, eez268514@iitd.ac.in, huz248382@hss.iitd.ac.in}


\usepackage{comment}
\usepackage{subcaption}

\begin{document}

\maketitle 

\begin{abstract}

    The paper introduces the first dataset for the Oinam language, an endangered language spoken by approximately 3,000 people in Oinam Village, part of the Poumai Naga community in Manipur, Northeast India. This dataset, named ONE-CON (Oinam-English CONversational Dataset), comprises parallel sentences in Oinam and English. It has been benchmarked for machine translation using three approaches: fine-tuning a pretrained model (NLLB), a vanilla Transformer with Byte-Pair Encoding (BPE), and In-Context Learning (ICL) with large language models. The best result was achieved by fine-tuning NLLB, with a BLEU score of 5.79.
    


\end{abstract}

\section{Introduction}
Machine translation has undergone significant advancements since the introduction of the Vanilla Transformer architecture by \cite{vaswani2017attention}. For widely spoken languages such as English, French, and Hindi, numerous models have achieved impressive performance. This success is largely attributed to the abundance of well-structured data available for these languages, including books, subtitles, and transcribed videos. These languages are typically categorized as High-Resource Languages (HRLs). Large Language Models (LLMs) possess sufficient exposure to HRLs, enabling them to perform basic translation tasks with high efficiency and satisfactory accuracy. In contrast, many other languages fall far behind HRLs in terms of both data availability and the degree of understanding encoded within LLMs.
In the north-eastern region of India, most languages do not even qualify as Low-Resource Languages (LRLs); instead, they can be categorized as No-Resource Languages \cite{thakur2024towards}. One such language is Oinam, considered for this study. According to native speakers, Oinam does not have its own script; instead, the Latin script (Roman) is used for transcription. Oinam is an endangered Trans-Himalayan language spoken by approximately 3,000 speakers in the Oinam village of the Poumai Naga community, located in Manipur, northeast India, and is locally known by the endonyms \textit{Onaemila} and \textit{Ngila}. The language belongs to the Angami–Pochuri clade of the Trans-Himalayan (Sino-Tibetan) language family. Oinam village itself is one of the 100 Poumai Naga villages distributed across three administrative circles, Paomata, Lepaona, and Chilivai, mainly in Manipur and partly in Nagaland.  The Oinam language is distinct from the language spoken by other members of the Poumai Naga community, requiring Oinam speakers to learn the Poumai Naga language, also known as Poula (ISO 639-3: pmx), a koine (mixture of dialects) that is mutually intelligible throughout the Poumai Naga area \cite{Veikhoo2021Grammar}. Neither Poumai Naga nor Oinam appears in most major classifications of Sino-Tibetan languages (e.g. \cite{benedict1972,matisoff1978,bradley2002,vandriem2014}), although Poumai Naga is listed in \cite{eberhard2024} as part of the Angami–Pochuri subgroup of the Tibeto-Burman (or Trans-Himalayan) family. 

This study introduces a novel dataset in the Oinam language, named ONE-CON, with the broader goal of contributing to the preservation and computational empowerment of endangered and under-resourced languages. Our motivation comes from the urgent need to develop high quality diversity-rich resources for such languages, thereby enabling communities in these regions to access better education, healthcare, and technological opportunities. As a foundational step, we focus on providing reliable translations into a highly resourced language, English. To achieve this, we explore and evaluate three distinct approaches for Oinam-to-English translation.

Focusing on the domain of low-resource machine translation, this research makes the following contributions:

\begin{enumerate}
    \item ONE-CON dataset is developed for the Oinam language, which will serve as a benchmark for future research. To the best of our knowledge, this is the first publicly available dataset in the Oinam language.
    \item An evaluation of three translation approaches is conducted: fine-tuning of a pretrained model, a vanilla Transformer with Byte-Pair Encoding (BPE), and In-Context Learning (ICL). Among these, fine-tuned NLLB model achieved the best performance with a BLEU score of 5.79.
\end{enumerate}

\section{Related Work}

Efforts to document critically endangered languages using modern computational linguistic methods have gained traction in recent years. With regard to the languages of Northeast India, some preliminary efforts have been made particularly in developing ASR models for these low-resource languages \cite{Terhiija2019spoken}. Below, we describe several publicly available datasets for low-resource Indian languages.

Indic-ST : \cite{sethiya2025indic} introduce Indic-ST, a speech to text translation dataset which focuses on low resource Indic languages. Indic-ST consists of diverse scripts from over 15 Indic languages like Bengali, Kannada, Oriya etc. and 6800 hours of English audio, amounting to 900 GB in size. The dataset  involves context from 4 domains - education, news, conversational audio and religious text.

IndiSentiment140: \cite{kumar2024indisentiment140} explore machine translation to develop a novel dataset for sentiment analysis for low-resource languages. IndiSentiment140 consists of data from 22 Indian languages. The authors employ Google translate for developing the dataset. The study shows the effectiveness of machine translation in tackling the challenge of sentiment analysis in the low-resource language community.

Northeast corpus: \cite{tonja2023first} propose an initial parallel corpus for 13 very low-resource languages of Northeast India (e.g., Adi, Karbi). However, their methodology relies entirely on web crawlers to collect pre-existing digital texts from Bible-related websites \cite{tonja2023first}. While geographically relevant, this approach restricts the dataset to a single religious domain and assumes the existence of written online texts. In contrast, our work focuses on an unwritten, endangered language, building a multi-domain conversational dataset from scratch via primary fieldwork.

POS Tagging Dataset: For the task of POS (Part of Speech) tagging, \cite{kumar2024part} introduce a dataset consisting of extremely low resource languages in India. The dataset includes 4 Indian languages namely, Angika, Bhojpuri, Magahi and Hindi, making it the first NLP resource for Angika. The work contributes to expanding NLP reach for Indian regional languages and also establishes baselines using SOTA pretrained language models.

IndicGenBench: \cite{singh2024indicgenbench} propose a multilingual benchmark dataset for evaluation of LLMs on tasks like machine translation, text summarization and cross-lingual question answering. IndicGenBench comprises 29 Indian languages spanning 13 scripts and 4 language families providing evaluation data for under-represented Indic languages. Open source LLMs like GPT-3.5, PaLM-2, Llama etc. were evaluated on IndicGenBench with various settings.

\section{ONE-CON: Oinam-English CONversational dataset}

\subsection{Motivation and research objectives}

The urgency of developing computational resources for endangered languages like Oinam stems from two complementary imperatives:

\begin {itemize}    

	 \item Preservation and Documentation: With only approximately 3,000 speakers, many elderly, the linguistic knowledge embodied in Oinam faces imminent extinction. Digital resources serve as permanent records of the language’s phonological, morphological, and syntactic structures, ensuring that this knowledge persists regardless of the number of future speakers.
	 \item Technological Empowerment: Endangered language communities have historically been excluded from the digital revolution. The lack of machine translation systems, speech recognition tools, and text generation models means speakers cannot access modern educational platforms, digital healthcare services, or technological opportunities in their native language. By creating computational resources, we bridge this digital divide.
\end{itemize}
Our research motivation emerges from the recognition that developing high-quality, diversity-rich resources for endangered languages requires foundational work. As a first step in this direction, we focus on providing reliable translations into a highly resourced language (English) to enable preliminary translation systems and facilitate future tool development.

\subsection{Data collection}
\begin{figure}[t]
  \centering
  \includegraphics[width=\linewidth]{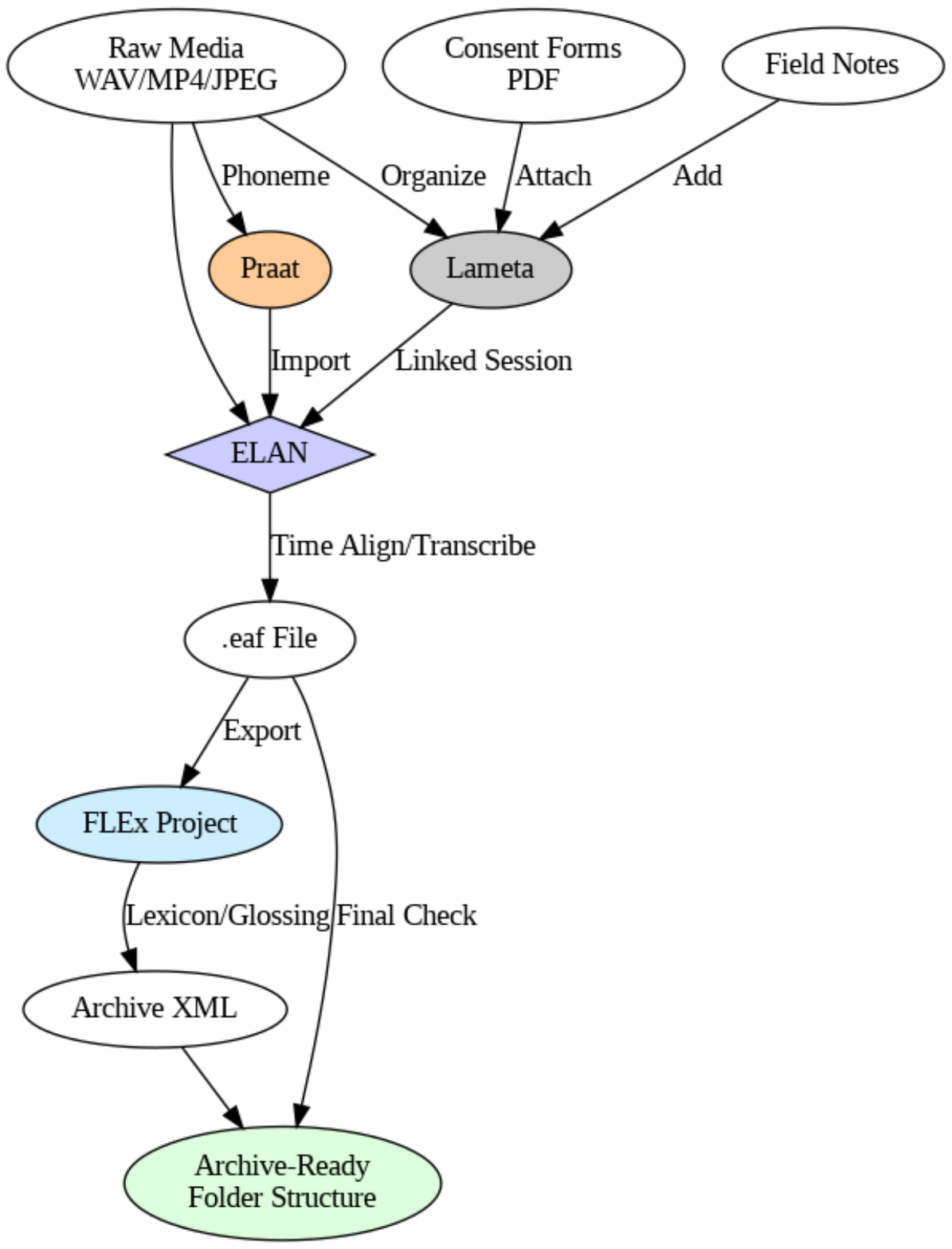}
  \caption{Data-management-workflow.}
  \label{fig:data-management-workflow}
\end{figure}

The data were audio-video recorded, with native speakers discussing or sharing views on a given topic to elicit naturalistic conversation. The device used was a Tascam audio recorder fitted with a Rode NTG shotgun microphone, connected to a Panasonic camcorder, with all participants kept in frame. Depending on the topic, the number of participants ranged from two to ten individuals. All data were organized according to a proper metadata framework using Lameta \cite{Hatton2021Lameta}. A data management workflow is given in Figure~\ref{fig:data-management-workflow}.

Informed consent was obtained from all participants prior to any recording, following the ethical protocols established by the Endangered Languages Documentation Programme (ELDP). Participants were provided with information about the project in advance, both verbally and in written form, including details about the nature and purpose of the research. Participants were also provided with an honorarium in accordance with ELDP guidelines. As per the wishes of the community members, the data are made openly accessible through the ELAR archive: \cite{elar_dk0675}

Using ELAN \cite{sloetjes2008annotation}, the data were annotated for transcription and translation at the phrase level. As the data size for every recording session was large, the data were compressed using FFmpeg before being imported into ELAN. The data were chunked into phrases, and these phrases were transcribed and translated. The audio data duration ranges from 20 minutes to 1 hour and 20 minutes per topic. Roman characters closely resembling the phonetics were used, as the community does not have a script of its own. As of now, we have 20 hours of annotated data, which are used for training the model. This dataset comprises 16 naturalistic conversations in which speakers discussed assigned topics among themselves (see Figure~\ref{fig:topic_distribution}). Transcription and translation were manually carried out by two Research Associates employed in the lab, both of whom are native speakers of the language. All these transcript data were then imported to FLEx for morpheme-level annotation \cite{FLEx}. After morpheme-level annotation, the data were imported back into ELAN and then exported as a CSV file. Using the CSV data, ONE-CON was developed for the language, as an effort to preserve the status of languages that, to date, have had no resources available; Data on Oinam (reported as Onaeme la) is archived by the Centre for Endangered Languages, Tezpur University, though this data is not publicly accessible \cite{Onaemela2020metadata}.

\subsection{Data preprocessing}
For this work, we only used the audio data. Based on the transcribed and translated data in both Oinam and English, a parallel corpus was constructed, with Oinam represented in the Roman script (as it lacks a native script) alongside English. Before splitting the dataset into training and test sets, the data underwent basic preprocessing. The text was lowercased, and irrelevant characters, extra whitespace, and entries with missing translations were removed. Since ONE-CON is a conversational dataset, certain phrases are naturally repeated. Therefore, duplicate instances of such phrases were removed. The number of instances in the training and test sets is presented in Table~\ref{tab:dataset_stats}.


\subsection{About ONE-CON}
\begin{figure*}[t]
  \centering
  \includegraphics[width=0.9\linewidth, height=10 cm]{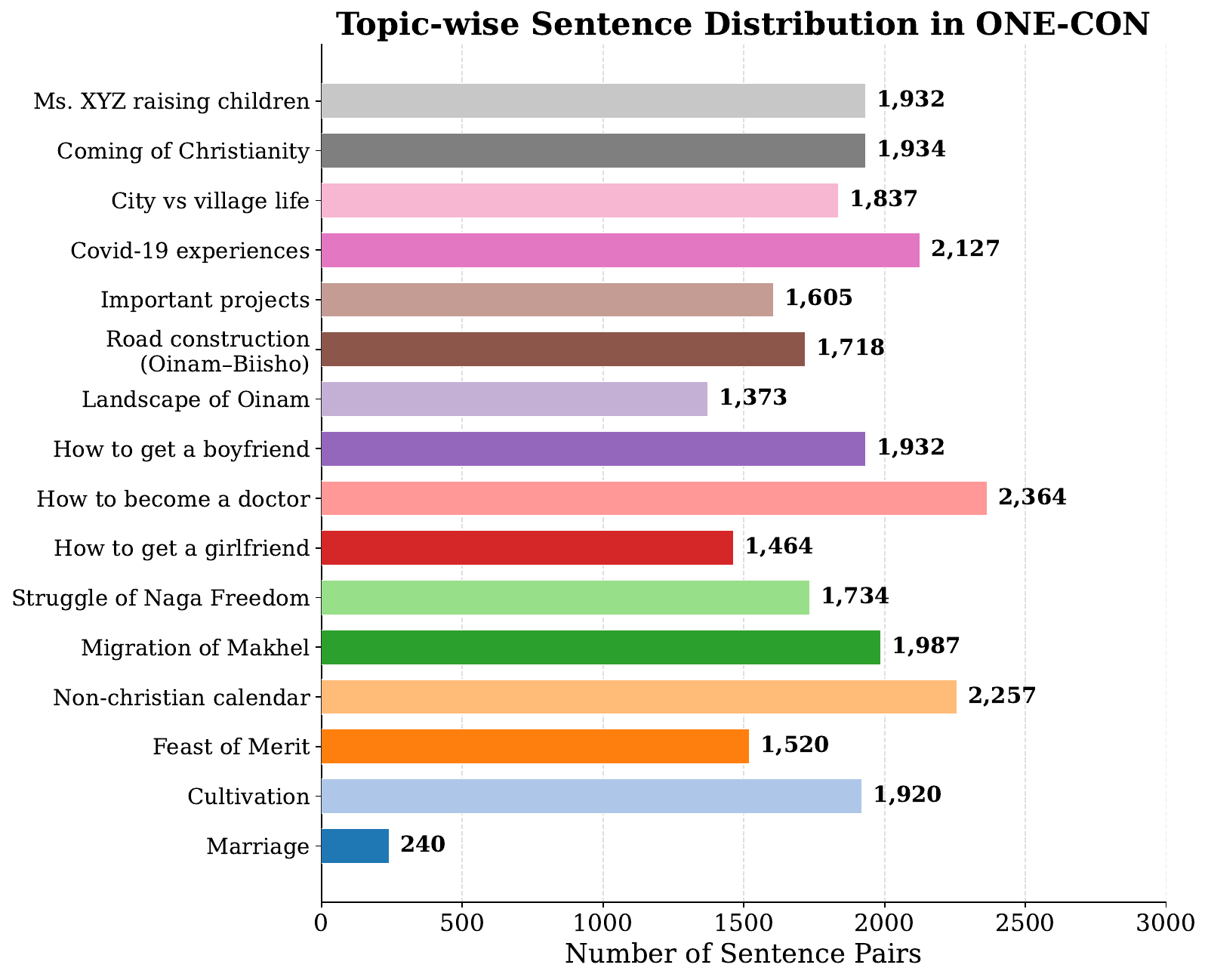}
  \caption{Topic-wise sentence distribution in the ONE-CON dataset.}
  \label{fig:topic_distribution}
\end{figure*}

ONE-CON, as the name suggests, is a conversational dataset. It captures multi-turn conversations between native speakers on given topics. ONE-CON was built with the aim of ensuring diversity in data to enrich language resources. Unlike \cite{tonja2023first}, which focuses on the religious domain, ONE-CON covers a wide range of topics, as shown in Figure~\ref{fig:topic_distribution}. 

To evaluate model performance rigorously and prevent data leakage, the cleaned parallel corpus of 26,353 sentence pairs was partitioned using a nested random split with a fixed random seed ($seed=42$). The dataset was first split into a preliminary training set (90\%) and a dedicated test set (10\%). The preliminary training set was subsequently partitioned into a final training set (90\%) and a validation set (10\%). This produced an effective split ratio of approximately 81\% training (approx. 21,346 pairs), 9\% validation (approx. 2,372 pairs), and 10\% testing (approx. 2,635 pairs). To guarantee strict isolation and prevent evaluation bias, data cleaning and deduplication were conducted prior to partitioning, while model tokenization and sequence preprocessing were executed independently within each split. The validation set was utilized solely for hyperparameter monitoring, early stopping, and model selection, whereas the final evaluation metrics (BLEU, ChrF, TER and METEOR) were computed exclusively on the held-out test set. Additionally, the dataset statistics are provided in Table~\ref{tab:dataset_stats}.

\begin{table}[htbp]
\caption{Descriptive statistics of the ONE-CON dataset.}
\centering
\begin{tabular}{l c}
\toprule
\textbf{Statistic} & \textbf{Value} \\\midrule
Total sentence pairs           & 26,353 \\
\midrule
Total training pairs           & 21,346 \\
Total validation pairs         & 2,372 \\
Total testing pairs            & 2,635 \\\midrule
Avg. tokens (Oinam)            & 4.79 \\
Avg. tokens (English)          & 5.65 \\\midrule
Max tokens (Oinam)             & 18 \\
Max tokens (English)           & 31 \\\midrule
Min tokens (Oinam)             & 1 \\
Min tokens (English)           & 1 \\\midrule
Std. dev. tokens (Oinam)       & 2.31 \\
Std. dev. tokens (English)     & 3.16 \\\midrule
Avg. characters (Oinam)        & 22.39 \\
Avg. characters (English)      & 28.37 \\\midrule
Vocabulary size (Oinam)        & 13,717 \\
Vocabulary size (English)      & 8,588 \\
\bottomrule
\end{tabular}

\label{tab:dataset_stats}
\end{table}

\section{Results for machine translation}

\subsection{Vanilla Transformer with BPE}

The Vanilla Transformer, introduced by Vaswani et al. \cite{vaswani2017attention}, is a sequence-to-sequence neural architecture based entirely on self-attention, eliminating the recurrence used in RNN-based models. It employs an encoder to learn contextual representations of the source sequence and a decoder to generate the target sequence. Multi-head self-attention enables efficient modeling of long-range dependencies, while Byte Pair Encoding (BPE) is commonly used to tokenize text into subword units, reducing the out-of-vocabulary problem and improving translation for low-resource languages.
For the Oinam-English translation task, we trained a Transformer model from scratch. The source and target texts were tokenized using separate SentencePiece BPE models with vocabularies of approximately 7k tokens each. The model consisted of four encoder and four decoder layers with an embedding dimension of 256, a feed-forward hidden dimension of 512, and eight attention heads per layer. Sinusoidal positional encodings were used, and the model was trained for 100 epochs using the Adam optimizer with a learning rate of  $5\times10^{-4}$, a batch size of 256, and a dropout rate of 0.1 throughout the network to mitigate overfitting. All experiments were conducted on two NVIDIA GPUs using PyTorch. Sample inference results on ONE-CON’s test set using the vanilla transformer with BPE are presented in Table~\ref{tab:qualitative_examples}.

\begin{table}[h]
\caption{Fine-tuning configuration for NLLB-200 on the Oinam--English dataset.}
\centering
\resizebox{\columnwidth}{!}{%
\begin{tabular}{p{0.42\columnwidth} p{0.55\columnwidth}}
\toprule
\textbf{Parameter} & \textbf{Value} \\
\midrule
Source / Target Lang & \texttt{unk\_Latn} $\rightarrow$ \texttt{eng\_Latn} \\
Max input / output length & 128 / 128 tokens \\
Train / Val / Test split & 81\% / 9\% / 10\% (nested, seed 42) \\
Batch size (train / eval) & 4 / 4 (grad. accum. = 4) \\
Effective batch size & 16 \\
Learning rate & 3e--5 \\
Optimizer & AdamW \\
Epochs & 100 (early stopping patience = 3) \\
Warmup ratio & 0.1 \\
Generation decoding & Beam search, max length 128 \\
Hardware & 2 NVIDIA GPUs (CUDA) \\
\bottomrule
\end{tabular}%
}
\label{tab:nllb_setup}
\end{table}

\subsection{Fine-tuning NLLB}

\begin{figure*}[t]
    \centering

    \begin{subfigure}{0.48\linewidth}
        \centering
        \includegraphics[width=\linewidth]{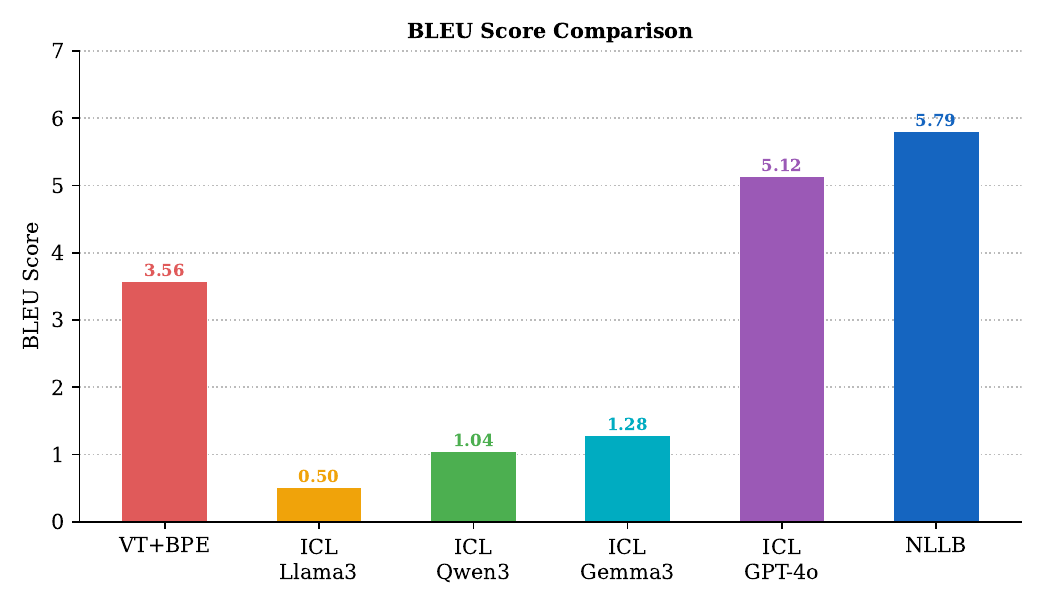}
        \caption{BLEU}
        \label{fig:bleu}
    \end{subfigure}
    \hfill
    \begin{subfigure}{0.48\linewidth}
        \centering
        \includegraphics[width=\linewidth]{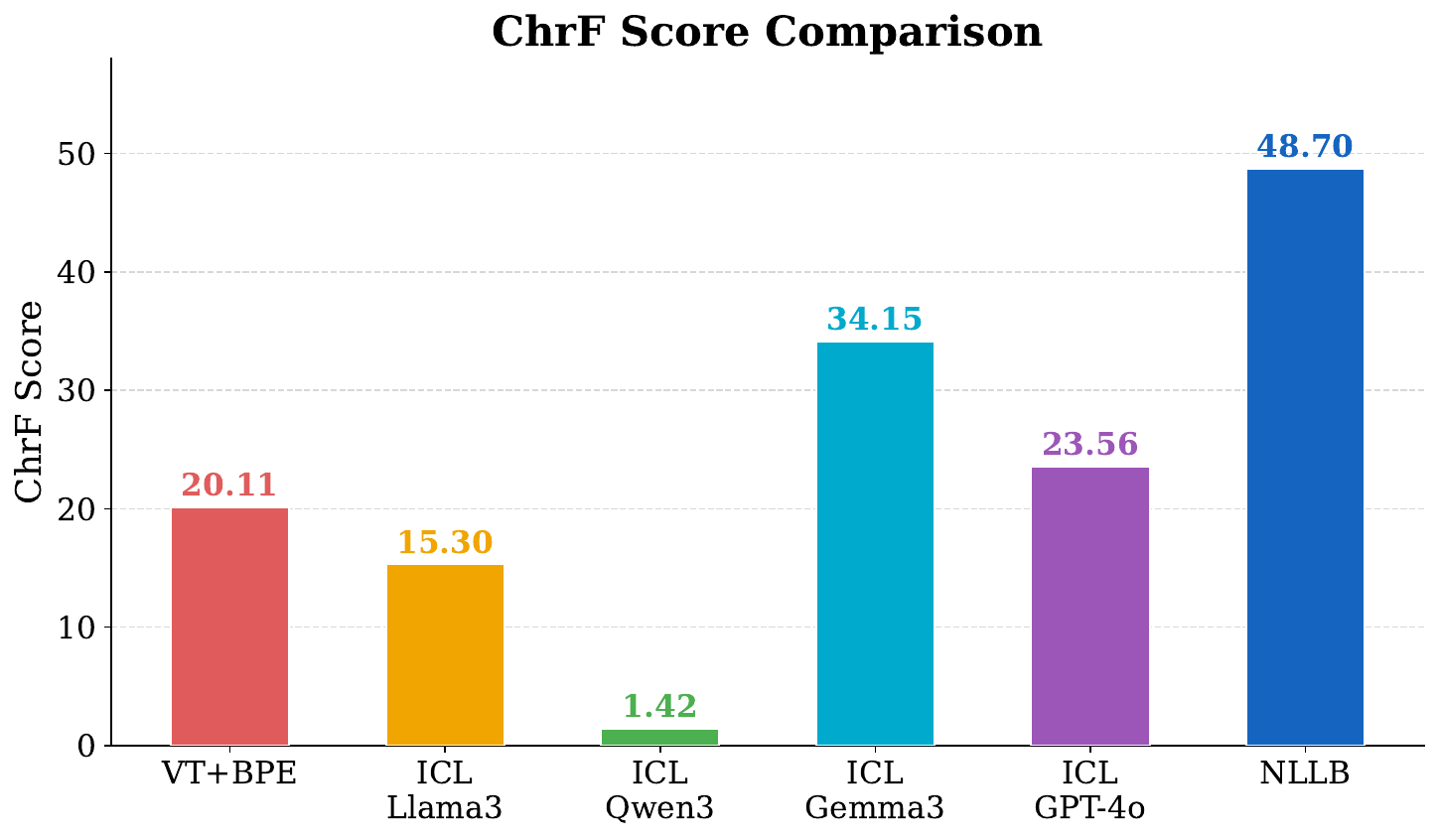}
        \caption{ChrF}
        \label{fig:chrf}
    \end{subfigure}

    \vspace{0.3cm}

    \begin{subfigure}{0.48\linewidth}
        \centering
        \includegraphics[width=\linewidth]{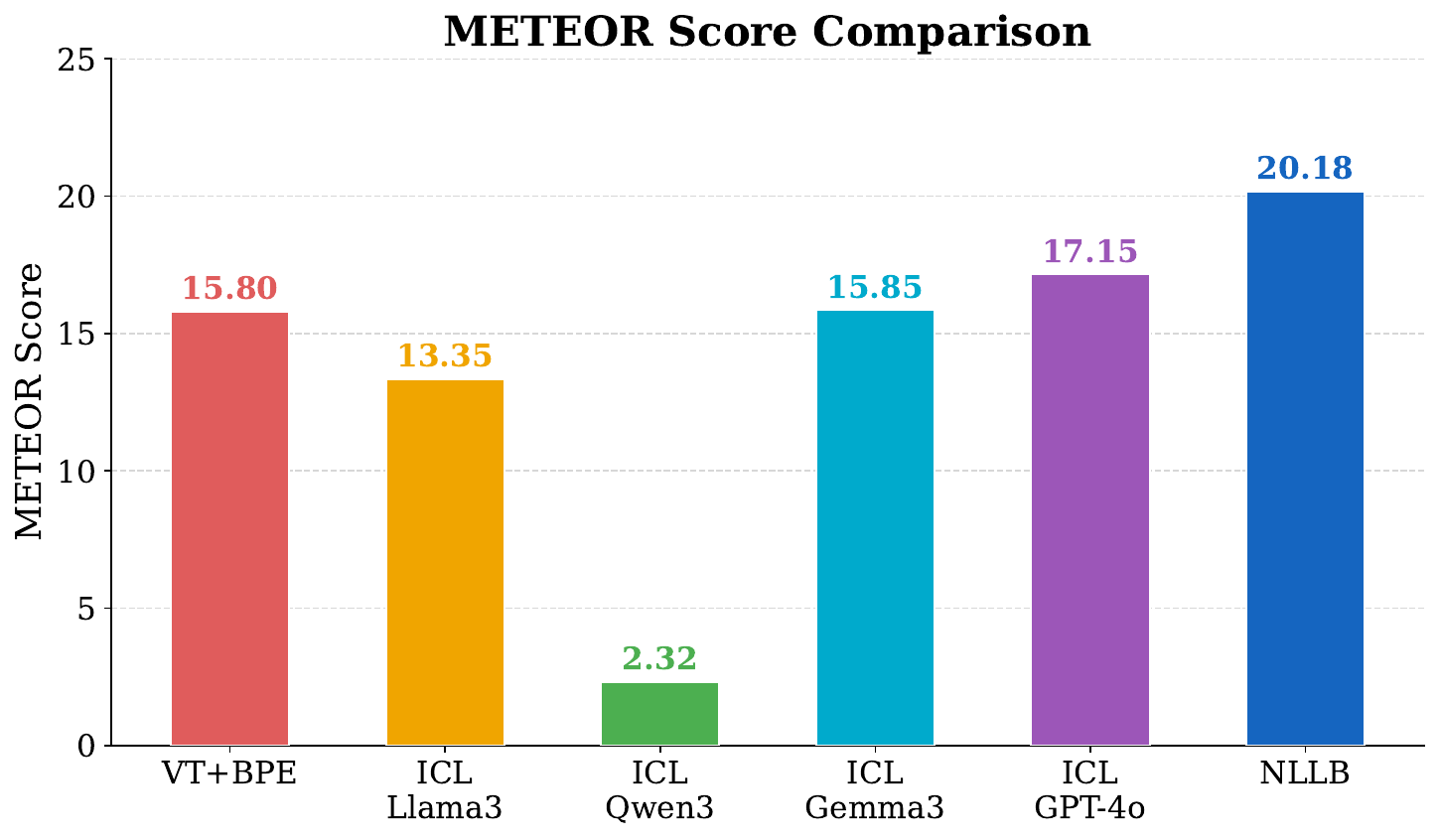}
        \caption{METEOR}
        \label{fig:meteor}
    \end{subfigure}
    \hfill
    \begin{subfigure}{0.48\linewidth}
        \centering
        \includegraphics[width=\linewidth]{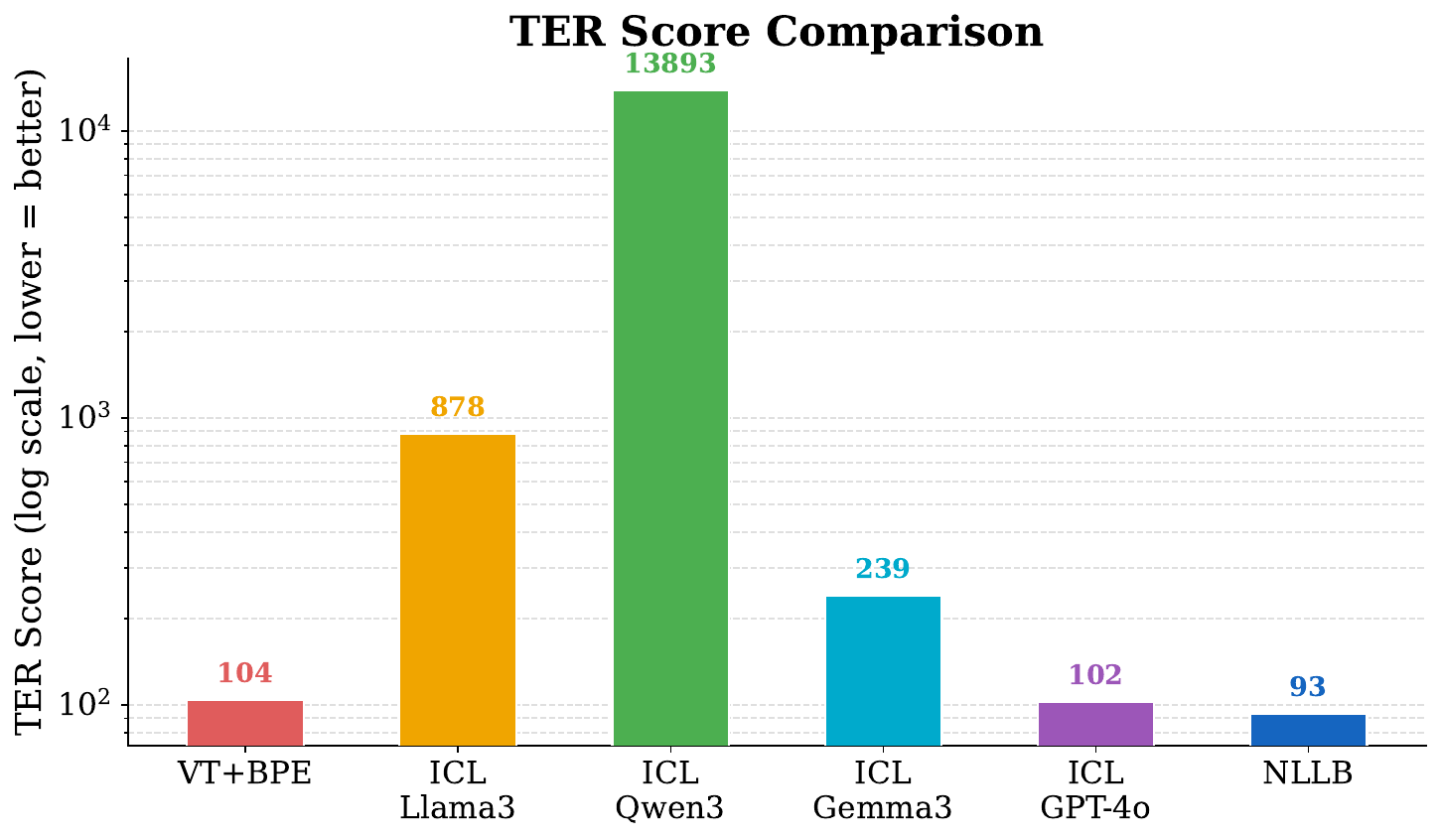}
        \caption{TER (log scale)}
        \label{fig:ter}
    \end{subfigure}

    \caption{Comparison of machine translation evaluation metrics on the ONE-CON dataset.}
    \label{fig:all_metrics}
\end{figure*}

No Language Left Behind (NLLB) \cite{team2022no} is a multilingual encoder-decoder neural machine translation model developed by Meta to support translation across hundreds of languages. It is pretrained on large-scale multilingual parallel corpora using a shared subword vocabulary, enabling a single model to perform translation between many language pairs. Owing to its multilingual pretraining and encoder-decoder architecture, NLLB has demonstrated strong performance, particularly for low-resource machine translation. Hyperparameters are listed in Table~\ref{tab:nllb_setup}. As shown in Table~\ref{tab:mt_results} and Figure~\ref{fig:all_metrics}, the best results were achieved by fine-tuning NLLB on the ONE-CON dataset. Although Oinam was not included in NLLB's original pretraining corpus, supervised fine-tuning enabled successful cross-lingual transfer and parameter adaptation to the language. We attribute this adaptation capacity to the multilingual representations acquired during pretraining—particularly from other Trans-Himalayan and Latin-script languages—and the use of a shared subword vocabulary, which enables the model to effectively represent previously unseen Latin-script tokens. The superior performance of fine-tuned NLLB further motivated us to investigate the effectiveness of subword-based tokenization through our Transformer+BPE baseline.

\begin{table}[htbp]
\caption{Evaluation of MT on the ONE-CON Dataset.}
\centering
\resizebox{\columnwidth}{!}{%
\begin{tabular}{lrrrr}
\toprule
\textbf{Approach} & \textbf{BLEU} & \textbf{ChrF} & \textbf{TER} & \textbf{METR.} \\
\midrule
Vanilla Transformer + BPE & 3.56 & 20.11 & 104.20 & 15.80 \\
ICL with Llama 3          & 0.50 & 15.30 & 878.39 & 13.35 \\
ICL with Qwen3            & 1.04 & 1.42  & 13892.91 & 2.32 \\
ICL with Gemma3           & 1.28 & 34.15 & 239.41 & 15.85 \\
ICL with GPT-4o-mini      & 5.12 & 23.56 & 102.33 & 17.15 \\
NLLB (fine-tuned)         & 5.79 & 48.70 & 92.76 & 20.18 \\
\bottomrule
\end{tabular}%
}
\label{tab:mt_results}
\end{table}

\subsection{ICL for machine translation}

Several studies \cite{pei2025understanding,zhu2024towards} have explored ICL for machine translation because it is computationally efficient (requiring no fine-tuning) while often producing competitive translations. To assess its effectiveness on the Oinam language, we evaluated four recent instruction-tuned LLMs: Llama 3 (Meta) \cite{grattafiori2024llama}, Qwen3 (Alibaba) \cite{yang2025qwen3}, Gemma3 (Google) \cite{finkelstein2026translategemma}, and GPT-4o-mini (OpenAI) \cite{achiam2023gpt}. These models differ in architecture and training data but all exhibit strong multilingual reasoning and text generation capabilities, making them suitable candidates for low-resource translation.
To evaluate how LLMs respond to Oinam, a language to which they have had no prior exposure, we employed ICL with traditional BM25 retrieval to select five representative Oinam–English translation pairs as demonstrations. These examples were incorporated into 5-shot prompts provided to each model during inference (see Table~\ref{tab:bm25_setup}).
Although none of the evaluated models were pretrained on Oinam, the retrieved in-context examples enable them to infer translation patterns from a small number of demonstrations. This highlights the potential of ICL as a practical approach for machine translation in extremely low-resource languages. Sample inference results from the ONE-CON test set using GPT-4o-mini are presented in Table~\ref{tab:qualitative_examples}.

\begin{table}[h]
\caption{Implementation details for the BM25-based in-context translation setup on the Oinam--English dataset.}
\centering
\resizebox{\columnwidth}{!}{%
\begin{tabular}{p{0.42\columnwidth} p{0.55\columnwidth}}
\toprule
\textbf{Parameter} & \textbf{Value} \\
\midrule
Retrieval method & BM25 (Okapi formulation) \\
Number of retrieved examples ($k$) & 5 \\
Model provider & Groq, OpenAI \\
Models used & \texttt{Qwen3-32B}, \texttt{Llama3-8B}, \texttt{Gemma3-9B}, \texttt{GPT-4o-mini} \\
Prompt temperature & 0.3 \\
Batching strategy & Sequential per query (one test sentence per prompt) \\
Hardware & CPU-based inference via Groq and OpenAI APIs \\
Tokenizer & Unicode letter/digit regex-based normalization \\
Retrieval granularity & Sentence-level \\ \bottomrule
\end{tabular}
}
\label{tab:bm25_setup}
\end{table}

\begin{table*}[t]
\centering
\caption{Qualitative translations samples from the ONE-CON test set.}
\label{tab:qualitative_examples}
\small
\setlength{\tabcolsep}{4pt}
\begin{tabular}{p{2.8cm} p{3.2cm} p{3.2cm} p{3.2cm} p{2.8cm}}
\hline
\textbf{Source (Oinam)} & \textbf{Reference (English)} & \textbf{GPT-4o-mini} & \textbf{Vanilla Transformer} & \textbf{NLLB}\\
\midrule
rokaome lai class fellow daido he thama nemae ah yo shae & i did not know that they were class fellows & they are not aware of who their class fellows are & they are not aware that they were classmates & i dont know who my classmate is \\
\midrule
phouvaile nae dailo daino phouvai paelao & and learning that it is also available at PHOUVAI, I went there & the villagers said that they would go to PHOUVAI & upon reaching PHOUVAI all the villagers were at fields & it is said that there will be some chasing after the bull\\
\midrule
zhi le vaneo poungphu le figure le vashi va changkhoungneo & she is beautiful she has good physiques and has a good figure and everything is good with her & she has a beautiful figure and appearance that captivates attention & she has a beautiful physique and figure that captivates attention & even the looks of the body and the figures are all good\\
\midrule
bu lao da do ka le & they did the genna for the first tasting of paddy grain & what does it mean bu lao &  it seems like a lie & while working in the paddy fields\\
\midrule 
tapuh kheno pe ziiphangboung ziiphangboung nii & and smash their heads against the stone tapuh & they are always arguing and bickering & the stone platform is assembled with stones & the villagers would give us ziiphangboung\\ 
\bottomrule
\end{tabular}
\end{table*}

\section{Conclusion and future work}
In this paper, we introduce ONE-CON, the first-ever dataset curated for the Oinam language, to preserve endangered languages and advance their technological development. With the release of this dataset, we aim to facilitate further research on Low-Resource Languages (LRLs), particularly those with a small base of native speakers and limited or no online resources. Future work includes releasing an extended version of the dataset annotated with Part-of-Speech (POS) tags to support the development of Named Entity Recognition (NER) systems for such languages. Additionally, we plan to develop and release text-to-speech and speech-to-text models for Oinam. We also encourage the creation of similar parallel datasets for other no-resource languages to enable the development of preliminary translation systems, thereby connecting speakers of these languages with modern technological advancements.

\section{Limitations}
The ONE-CON dataset serves as an initial effort to introduce language technology, particularly in the form of machine translation, to support and promote Oinam language. However, several limitations remain. First, the scope of the dataset should be expanded to include a broader range of topics and domains. Furthermore, since ONE-CON is limited to conversational data, it does not encompass other linguistic resources such as question–answer pairs, dictionaries, or sentence-level parallel corpora.

\section{Acknowledgments}

This work was supported by the Endangered Languages Documentation Programme (ELDP), Grant ID IPF0383, “Documentation of Oinam, a dialect of Poumai Naga.” The project was hosted at CNRS, Paris, from 2022 to 2024 and subsequently moved to IIT Delhi, where it continued from 2025 to 2026. Principal Investigator: Sahiinii Lemaina Veikho. We would like to express our sincere gratitude to the Oinam community members for their valuable support and cooperation throughout the project. In particular, we are grateful to Dr. Ngupani Tao, Secretary of the Poumai Literature Society, Mr. Shang Khai, Ms. Helina, and Ms. Khyla for their generous help and support. We are happy that the outcomes of this project will contribute to the continued documentation, preservation, and development of the Oinam language and will serve as a resource for the community.  %
\section{Generative AI use disclosure}
The authors used an AI-based language tool solely for grammatical correction and language polishing during the preparation of this manuscript. The tool was not used to generate scientific content, research methodology, analysis, results, or conclusions. The authors take full responsibility for the content and accuracy of the manuscript.

\bibliographystyle{IEEEtran}
\bibliography{references}

\end{document}